\documentclass[prl,showpacs,superscriptaddress,twocolumn]{revtex4-2}
\usepackage{amssymb,amsmath,xcolor,graphicx,psfrag}

\usepackage{hyperref, cancel}

\newcommand{\sgn}{\operatorname{sgn}}
\newcommand{\re}{\operatorname{Re}}
\newcommand{\im}{\operatorname{Im}}
\newcommand{\dd}{\mathrm{d}}

\begin{document}

\title{Exceptional points in momentum space and their fate in a\\ non-Hermitian Luttinger liquid}
\title{Universality and decay at an interacting exceptional point}

\author{Bal\'azs D\'ora}
\email{dora.balazs@ttk.bme.hu}
\affiliation{MTA-BME Lendület {``Momentum''} Open Quantum Systems Research Group, Institute of Physics, Budapest University of Technology and Economics,
Műegyetem rkp. 3., H-1111, Budapest, Hungary}
\affiliation{Department of Theoretical Physics, Institute of Physics, Budapest University of Technology and Economics, M\H uegyetem rkp. 3., H-1111 Budapest, Hungary}

\author{C\u at\u alin Pa\c scu Moca}
\affiliation{MTA-BME Lendület {``Momentum''} Open Quantum Systems Research Group, Institute of Physics, Budapest University of Technology and Economics,
Műegyetem rkp. 3., H-1111, Budapest, Hungary}
\affiliation{Department of Theoretical Physics, Institute of Physics, Budapest University of Technology and Economics, M\H uegyetem rkp. 3., H-1111 Budapest, Hungary}
\affiliation{Department of Physics, University of Oradea,  410087, Oradea, Romania}

\begin{abstract}
We study one-dimensional fermions with purely imaginary (non-Hermitian) backscattering. In momentum space,
second-order exceptional points (EPs) separate a $\mathcal{PT}$-symmetric region with real energies from a
$\mathcal{PT}$-broken window with imaginary energies, and the free dispersion is that of a tachyon. In the non-interacting case,
the EPs produce power-law correlations in the Green's function with the universal exponent $3/2$, reminiscent of a Luttinger liquid.
Interactions rotate the EPs into the complex momentum plane, turning the power laws into exponential decay and
capping the superluminal group velocity. Bosonization identifies the model as an imaginary sine-Gordon theory, whose
semiclassical, strongly interacting limit confirms the exponential decay. Matrix-product-state calculations on the
non-Hermitian ionic $t$--$V$ chain corroborate these results, which suggest a universal picture of interacting tachyons.
\end{abstract}

\maketitle 

\section{Introduction}

Non-Hermitian Hamiltonians provide an effective description of open quantum systems, where gain, loss or
continuous monitoring is conditioned on a measurement record~\cite{carmichael,daley,ashidareview}. Since the
realization that $\mathcal{PT}$-symmetric operators can possess entirely real spectra~\cite{Bender2007,bender2006,mostafazadeh2002},
non-Hermitian physics has developed into a broad field. Its applications range from single-mode lasing and enhanced sensing in
photonics~\cite{Feng2014,hodaei,ElGanainy2018,El-Ganainy2019} to unidirectional invisibility~\cite{Lin2011} and
non-Hermitian topological phases~\cite{zeuner,gongprx,Bergholtz2021}. Controlled dissipation is now routinely engineered in
exciton-polariton billiards~\cite{gao2015}, single-photon interferometry~\cite{PRXQ} and trapped ions~\cite{Lee2015}.
In ultracold atomic gases, tunable dissipation~\cite{barontini,Syassen,Labouvie} has allowed the observation of
$\mathcal{PT}$-symmetry breaking with fermionic atoms~\cite{li2019} and even the realization of a $\mathcal{PT}$-symmetric
quantum many-body system in an optical lattice~\cite{takasu}.

The hallmark of non-Hermitian spectra is the exceptional point (EP), where eigenvalues and eigenvectors coalesce and the
spectrum develops a square-root branch point~\cite{heiss,ElGanainy2018,Bergholtz2021}. EPs separate $\mathcal{PT}$-symmetric
regions with real eigenvalues from $\mathcal{PT}$-broken regions with complex-conjugate pairs and are regarded
as the non-hermitian counterpart of quantum critical points\cite{dora2019kibble}.
 In translation-invariant systems
they can appear in momentum space~\cite{shen2018,zhou2018}, so that real and imaginary dispersions coexist within the same band. The simplest
example, $E=\pm\sqrt{(vp)^2-g^2}$, is the dispersion of a tachyon, a particle with imaginary mass~\cite{feinberg}. Its group
velocity exceeds $v$ and diverges at the EPs, while modes with $|vp|<g$ have purely imaginary energies. Such tachyonic
dispersions have been simulated with trapped ions~\cite{Lee2015} and in photonic systems~\cite{Song2020}, and they
leave fingerprints in non-Hermitian linear response~\cite{linresp2}. Most of what is known about EPs concerns
non-interacting or few-body settings. How interactions affect them is much less understood~\cite{yu2024nonhermitian,zhong2025density}. 
In Hermitian correlated
systems, finite quasiparticle lifetimes can even create EPs in the single-particle spectrum~\cite{kozii,rausch2021};
in genuinely non-Hermitian systems, symmetries can protect EPs of
interacting fermions~\cite{schafer}, $\mathcal{PT}$-symmetric quantum critical points display anomalous renormalization
group flows~\cite{ashidasinegordon}, and correlations~\cite{dora2022,yamamoto,schwardt}. 
Whether EPs survive interactions, and which universal signatures they leave in correlation
functions, remains an open question.

One dimension is the natural place to address this question where interactions are the most effective due to reduced dimensionality.
In a Hermitian one-dimensional Fermi gas, even weak interactions destroy the Fermi-liquid and give rise to Luttinger liquid (LL) physics. 
It is characterized by 
power-law correlations
whose exponents depend on the interaction~\cite{giamarchi,delft,nersesyan}. A commensurate periodic potential, umklapp or spin backscattering can open 
a gap which is described by a
relevant sine-Gordon term~\cite{lutheremery,giamarchi} in bosonization, so that power-law correlations are replaced by exponential decay.

\begin{figure}[t]
\centering
\includegraphics[width=0.4\textwidth]{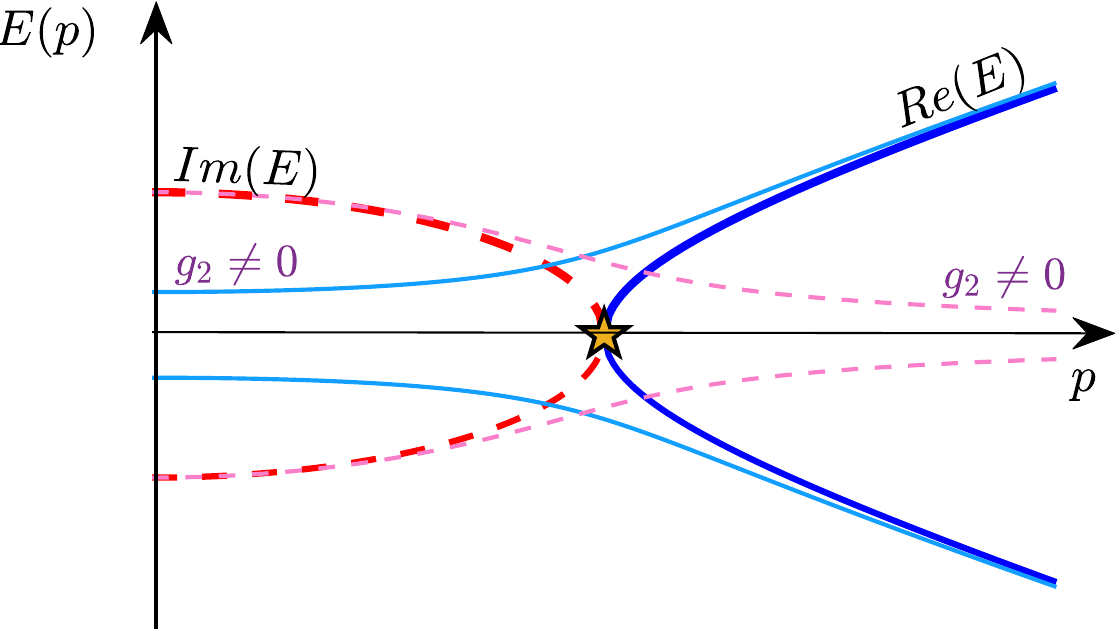}
\caption{Schematic real (solid) and imaginary (dashed) parts of the non-interacting, $g_2=0$ (dark) and interacting, $g_2\neq 0$ (light)
dispersion. The second-order EP of the free spectrum (orange star), which separates the $\mathcal{PT}$-symmetric and
$\mathcal{PT}$-broken regions, moves to complex momentum with interactions. Real and imaginary parts then never vanish
together on the real axis, and the momentum-resolved distinction between $\mathcal{PT}$-symmetric and broken modes is
lost. In the non-interacting limit, all real energy modes are superluminal.}
\label{fig:epspectrum}
\end{figure}

In this work we combine these two ingredients. We consider spinless fermions with an imaginary staggered potential $g$
and nearest-neighbour interaction $g_2$, the non-Hermitian ionic $t$--$V$ chain. Its continuum limit is a Dirac gas with purely
imaginary backscattering, whose EPs at $|vp|=g$ bound a window of $\mathcal{PT}$-broken momenta. We evaluate equal-time
correlations in the right stationary state selected by post-selected dynamics. For free fermions, the momentum
distribution is continuous, as in a Luttinger liquid, but has square-root singularities at the EPs. These produce
power-law correlations with the universal exponent $3/2$ and a charge-density wave (CDW) state. 
Interactions move the EPs off the real momentum axis, as shown schematically in Fig.~\ref{fig:epspectrum}. To first
order in the forward scattering $g_2$, the EPs rotate into the complex momentum plane by an angle $g_2/4v$, and the power
laws turn into exponential decay with correlation length $\xi=4v^2/g_2g$. In the language of tachyons, interactions
turn the imaginary mass into a complex one: the squared mass, $M^2=-g^2$ for free fermions, rotates into the complex
plane, and the superluminal group velocity, divergent at the EPs without interactions, is capped at
$v\sqrt{2v/g_2}$. Bosonization maps the model onto an imaginary sine-Gordon theory. Its semiclassical limit, which corresponds to strong correlations and where
$M^2$ becomes purely imaginary, confirms the exponential decay. 
 Matrix-product-state calculations on the ionic $t-V$ lattice model support these results.

\section{Model, exceptional point and universal exponent}\label{sec:model}

We consider spinless fermions with linearized dispersion,
\begin{equation}
H=\int\dd x\Big[-iv\big(R^\dagger\partial_xR-L^\dagger\partial_xL\big)+ig\big(R^\dagger L+L^\dagger R\big)\Big]
+H_{\rm int},
\label{eq:H}
\end{equation}
with $g>0$. The backscattering term is $i$ times a Hermitian operator; it arises from a staggered imaginary potential
on a lattice and describes a non-Hermitian charge-density wave (CDW)~\cite{gruner}. The interaction is
$H_{\rm int}=g_2\int\rho_R\rho_L+\frac{g_4}{2}\int(\rho_R^2+\rho_L^2)$, with chiral densities $\rho_{R}=R^\dagger R$ and
$\rho_L=L^\dagger L$.

For $H_{\rm int}=0$, the momentum blocks are
\begin{equation}
\mathcal H(p)=\begin{pmatrix}vp & ig\\ ig & -vp\end{pmatrix},\qquad E_\pm(p)=\pm\sqrt{v^2p^2-g^2}.
\end{equation}
Each block is $\mathcal{PT}$ symmetric, $\sigma_z\mathcal H^*(p)\sigma_z=\mathcal H(p)$, so its eigenvalues are either
real or complex conjugate pairs. The spectrum is real for $|vp|>g$ ($\mathcal{PT}$-symmetric modes) and purely imaginary for $|vp|<g$
($\mathcal{PT}$-broken window), with second-order EPs at $vp=\pm g$. Writing $E^2=(vp)^2+M^2$, the free dispersion is
tachyonic, $M^2=-g^2$: the group velocity $v^2p/E_+$ exceeds $v$ for all $|vp|>g$ and diverges at the EPs.

We evaluate expectation values in normalized right eigenstates,
$\langle O\rangle=\langle\Psi|O|\Psi\rangle/\langle\Psi|\Psi\rangle$, which describe the post-selected state of a
continuously monitored system. Under post-selected evolution
$|\psi(\tau)\rangle\propto e^{-iH\tau}|\psi_0\rangle$, the right eigenstate with the largest $\im E$ dominates at
long times. Among eigenstates with equal $\im E$, we take the one with the lowest $\re E$. For free fermions this
selects one fermion per momentum: $E=+i\varepsilon_p$ ($\varepsilon_p=\sqrt{|v^2p^2-g^2|}$) in the window, and the lower band,
$E=-\varepsilon_p$, outside it.

The stationary state is a Slater determinant of mutually orthogonal orbitals (different momenta), so all equal-time
correlations follow from the normalized single-mode amplitudes (End Matter). The momentum distribution of right movers
is
\begin{gather}
n_R(p)=\frac 12 -\dfrac{\varepsilon_p}{2vp}\Theta(|vp|-g),
\label{momdist}
\end{gather}
and $n_L=1-n_R$. Unlike a Fermi sea, $n_R$ has no jump; as in a Luttinger liquid~\cite{giamarchi,delft} it is
continuous, but with square-root non-analyticities at $|vp|=g$. These imply power-law spatial correlations with exponent
$1+\frac12=\frac32$, as we show below.

The normal Green's function is
\begin{gather}
G(x)\equiv \langle R^\dagger(x)R(0)\rangle=\int\limits_{-\infty}^\infty \frac{\dd p}{2\pi}\,n_R(p)\,e^{-ipx},
\end{gather}
with momentum integrals regularized by $e^{-\alpha|p|}$, $\alpha$ being the short-distance cutoff, and
$G(-x)=G(x)^*$. For $\alpha\ll|x|\ll v/g$, 
$G(x)\simeq\frac{i}{2\pi(x+i\alpha)}$. 
Because $n_R$ is continuous at $p=0$, the $1/x$ term cancels at large distance, and the asymptotics are
controlled by the square-root edges at the EPs:
\begin{equation}
G(x)\simeq-i\,\sgn(x)\sqrt{\frac{v}{8\pi g}}\;\frac{\sin(g|x|/v-\pi/4)}{|x|^{3/2}}
\label{eq:Glong}
\end{equation}
for $|x|\gg v/g$.
The anomalous Green's function, $F(x)\equiv\langle L^\dagger(x)R(0)\rangle$, behaves as
$F(x)\simeq\frac{g}{8v}-\frac{g}{2\pi v}\arctan\frac{x}{\alpha}$ for $\alpha\ll|x|\ll v/g$. At long distance, 
we find 
\begin{equation}
F(x)\simeq\sqrt{\frac{v}{8\pi g}}\;\frac{\cos(g|x|/v-3\pi/4)}{|x|^{3/2}}.
\label{eq:Flong}
\end{equation}
The $|x|^{-3/2}$ law is a direct signature of the EPs on the real momentum axis: although the spectrum has
zero-energy points there, the right state is not a Fermi sea, and there is no $1/x$ tail.

The stationary state forms a real CDW: $F(0)=g/8v$ gives
\begin{equation}
\delta n(x)=\frac{g}{4v}\,\cos2k_Fx.
\label{eq:dnfree}
\end{equation}  

The same exponent 3/2 characterizes hard core bosons as well. The fermionic and bosonic operators differ by a Jordan-Wigner string\cite{giamarchi},  which does not decay
in this case due to the finite CDW order. Therefore, the exponent  is a property of the EP singularity of the single-particle problem, and the statistics of the 
particles does not change it, because the CDW makes the string harmless.

\section{Weak interactions: the EPs leave the real axis}\label{sec:pert}

We now ask whether the universal exponent $3/2$ survives interactions. To first order in $H_{\rm int}$, the right
eigenstate is
$|R\rangle=|R_0\rangle+\sum_n|R_n\rangle\langle L_n|H_{\rm int}|R_0\rangle/(E_0-E_n)$, with $\langle L_n|$ the left
eigenstates. The one-body density matrix at this order is that of the right orbitals of an effective single-particle
Hamiltonian, with a Fock self-energy built from \emph{biorthogonal} contractions,
$\langle\cdot\rangle_b=\langle L_0|\cdot|R_0\rangle$ (End Matter); all observables remain right-state expectation
values. 
The Hartree term vanishes and $g_4$ only renormalizes $v$, so the relevant contribution is the Fock term
$-g_2\big(\langle L^\dagger R\rangle_bR^\dagger L+\langle R^\dagger L\rangle_bL^\dagger R\big)$, with, by the
Hellmann--Feynman theorem, $\langle L^\dagger R\rangle_b=\langle R^\dagger L\rangle_b=ig\Lambda$ with
\begin{equation}
\Lambda=\int\frac{\dd p}{2\pi}\,\frac{e^{-\alpha|p|}}{2E(p)}
=-\frac{1}{2\pi v}\Big[\ln\frac{2v}{\alpha g}-\gamma_E\Big]-\frac{i}{4v}
\label{eq:Lambda}
\end{equation}
with $\gamma_E$ Euler's constant\cite{gradstein}.
The real part comes from the $\mathcal{PT}$-symmetric modes, while the cutoff-independent imaginary part comes
entirely from the $\mathcal{PT}$-broken window. The effective Hamiltonian is Eq.~\eqref{eq:H} with $g\to\zeta g$,
$\zeta=1-g_2\Lambda$.

\begin{figure}[t]
\centering
\includegraphics[width=0.48\textwidth]{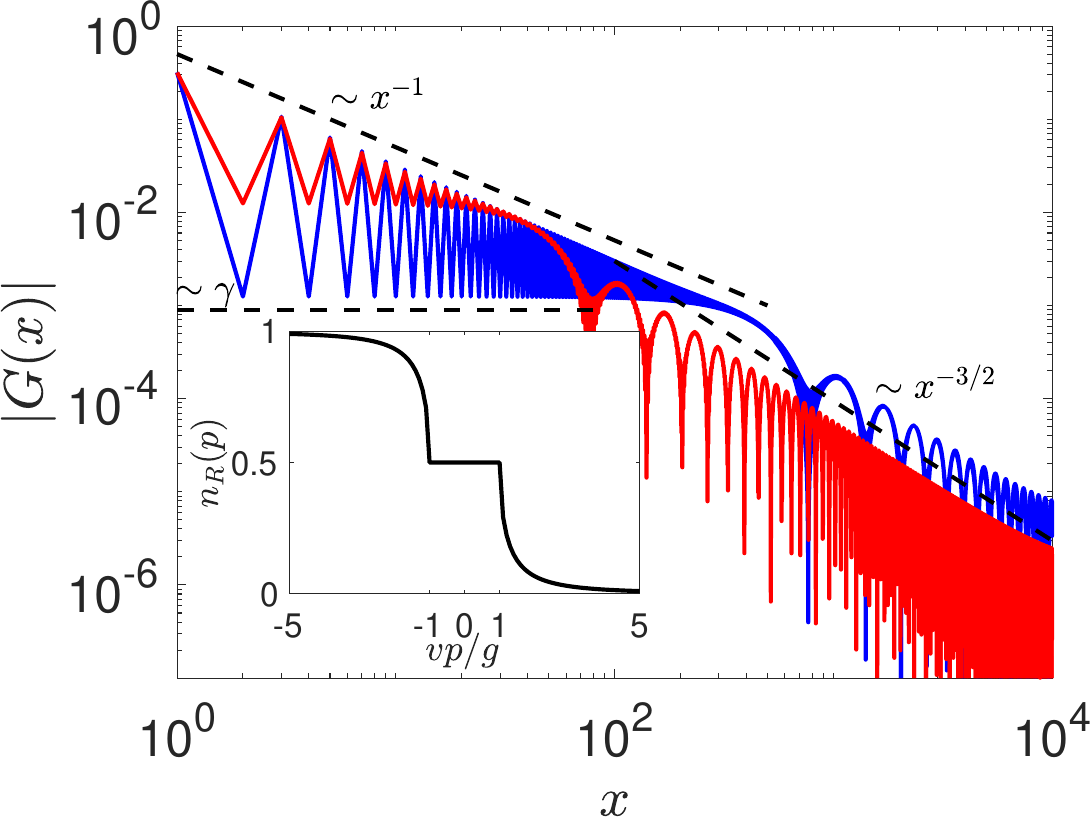}
\caption{Non-interacting Green's function of the non-Hermitian ionic $t$--$V$ chain for $\gamma/t=0.01$ (blue) and
0.1 (red), with $N=30000$ sites and periodic boundary conditions. The Hermitian $1/x$ behaviour at short distance
crosses over to the $|x|^{-3/2}$ law of Eqs .~\eqref{eq:Glong} and \eqref{eq:Flong}. The inset shows the momentum distribution $n_R(p)$ from Eq. \eqref{momdist}.}
\label{fig:greenep}
\end{figure}

This has two consequences. First, the EPs leave the real axis. The quasiparticle spectrum is $E=\pm\sqrt{v^2p^2-\zeta^2g^2}$, and the EPs
move to $vp_{EP}=\pm\zeta g$, rotated by $\varphi\simeq g_2/4v$ into the complex plane. On the real momentum axis the quasiparticle energies no longer vanish:
$\min_p|E|=|\zeta|g\sqrt{|\sin2\varphi|}\simeq g\sqrt{g_2/2v}$. Equivalently, the tachyonic mass becomes complex,
$M^2=-\zeta^2g^2$, with phase $\pi-2\varphi$ (up to the branch convention), and the group velocity is capped at
$\max_p|v^2p/E|=v/\sqrt{|\sin2\varphi|}\simeq v\sqrt{2v/g_2}$.
Second, the square-root singularities of the right-state occupations move to the complex momenta $\pm\zeta g/v$
and $\pm\zeta^*g/v$, so the power law acquires an exponential envelope,
\begin{equation}
G(x),\,F(x)\sim|x|^{-3/2}\,e^{\pm i\re p_{EP}|x|}\,e^{-|x|/\xi}
\label{eq:xi}
\end{equation}
with $\xi^{-1}=|\im p_{EP}|\simeq\frac{g_2\,g}{4v^2}$. The window of exactly
$\mathcal{PT}$-broken modes disappears, since no real momentum has a purely imaginary energy any more.

\section{Bosonization and the semiclassical limit}\label{sec:boson}

To test the perturbative picture beyond weak coupling, we turn to the opposite, strongly interacting limit. Using
the conventions of Ref.~\cite{giamarchi}, the slowly varying right and left movers are
$R(x),L(x)= \frac{1}{\sqrt{2\pi\alpha}}\,e^{-i[\phi(x)\mp\theta(x)]},$ respectively, and 
$R^\dagger L=\frac{1}{2\pi\alpha}e^{2i\phi}$, 
 and Eq.~\eqref{eq:H} becomes
\begin{equation}
H=\frac{u}{2\pi}\int\dd x\Big[K(\partial_x\theta)^2+\frac1K(\partial_x\phi)^2\Big]+\frac{ig}{\pi\alpha}\int\dd x\,\cos2\phi ,
\label{eq:SG}
\end{equation}
an imaginary sine-Gordon model with $K$\footnote{The LL parameter in the weak coupling limit of Eq. \eqref{eq:H} 
is $K=\sqrt{(2\pi v+g_4-g_2)/(2\pi v+g_4+g_2)}$} the LL parameter\cite{giamarchi}. 
Non-Hermitian sine-Gordon theories have been obtained by bosonizing $\mathcal{PT}$-symmetric fermions~\cite{naon2023path}, from a nonequilibrium spin-boson model~\cite{kulkarni2022derivation}.
The backscattering operator has scaling dimension $K$, so the mass scale obeys\cite{ashidasinegordon,giamarchi}
$\Delta\propto g^{1/(2-K)}$. Continuing this relation analytically in the phase of the coupling suggests that the EPs
sit at an angle
\begin{equation}
\varphi_K=\frac\pi2-\frac{\pi}{2(2-K)}=\frac{\pi(1-K)}{2(2-K)}
\label{eq:varphiK}
\end{equation}
from the real momentum axis. This form reproduces the first-order result, $\varphi\simeq\frac\pi2(1-K)=g_2/4v$, and
the semiclassical value $\varphi\to\pi/4$ derived below. 

For $K\ll1$ we expand Eq.~\eqref{eq:SG} around a stationary point to take its semiclassical limit\cite{iuccisinegordon}. The stationary points of $i\cos2\phi$,
$\phi_n=n\pi/2$, are real. 
The selection rule picks $n=0$, whose
classical term dominates the Gaussian zero-point correction for $K\ln(u/\Delta\alpha)\ll1$. To quadratic order,
\begin{equation}
H\simeq E_{\rm cl}+\frac{u}{2\pi}\int\dd x\Big[K(\pi\Pi)^2+\frac1K\Big((\partial_x\phi)^2-\frac{i\Delta^2}{u^2}\,\phi^2\Big)\Big]
\label{eq:Hsc}
\end{equation}
with $\Delta^2=\frac{4Kgu}{\alpha}$ and $\Pi=\partial_x\theta/\pi$. Each mode is an oscillator with complex frequency
\begin{equation}
\omega_k=\sqrt{(uk)^2-i\Delta^2},\qquad \re\omega_k>0,
\label{eq:omegak}
\end{equation}
where the branch is fixed by normalizability of the right ground state. The energy scale $\Delta$ plays the role of
$g$ in the fermionic problem, cf.\ $E_\pm(p)=\pm\sqrt{(vp)^2-g^2}$. The branch points of $\omega_k$ lie at
$uk=\pm\Delta e^{\pm i\pi/4}$, at angle $\pi/4$ from the real axis, consistent with Eq.~\eqref{eq:varphiK}. The
real-axis EP, where both real and imaginary parts vanish, is replaced by a smooth dispersion whose real and imaginary
parts are never both zero. The sharp boundary between $\mathcal{PT}$-broken and $\mathcal{PT}$-symmetric modes becomes
a crossover on the scale $uk\sim\Delta$.
These modes are never superluminal, $|d\omega_k/dk|\le u$ in the Gaussian approximation: the divergence of the group velocity at $K=1$ is fully
removed.

The right stationary state is a Gaussian centred at the real point $\phi=0$.
The correlators below are Gaussian
averages of these vertex operators in the right stationary state: $G(x)$ involves the combination
$\phi-\theta$ at $x$ and $0$, and $F(x)$ involves $\phi(x)+\phi(0)$ and $\theta(x)-\theta(0)$.

For $\Delta|x|\gg u$, Gaussian averaging gives (End Matter)
\begin{equation}
G(x)\simeq\frac{i\,\sgn(x)}{2\pi\alpha}\Big(\frac{e^{\gamma_E}\Delta\alpha}{2u}\Big)^{\frac{K+K^{-1}}{2}}
e^{-\frac K4+\frac{5}{4K}}\,e^{-|x|/\xi_{\rm sc}}
\end{equation}
with $\xi_{\rm sc}=2\sqrt2\,K u/\pi\Delta$.
In the same limit $|F(x)/G(x)|\to e^{-\frac\pi2\sgn(x)}$: the anomalous correlator is non-reciprocal. The
asymmetry grows linearly at short distance and saturates at a factor $e^\pi$ between $x$ and $-x$. It originates
from the field--momentum correlation of the right Gaussian state, which has no Hermitian analogue.
Therefore, we find that the Green's functions decay exponentially, starting from weak interaction to the strong coupling limit.
The weak-coupling and semiclassical limits therefore both give exponentially decaying Green’s functions;
the intermediate regime is address numerically.

Finally, $F(0)=\frac{1}{2\pi\alpha}\langle e^{-2i\phi}\rangle$ gives a CDW also in the semiclassical regime,
\begin{equation}
\delta n(x)=\frac{1}{\pi\alpha}\Big(\frac{e^{\gamma_E}\Delta\alpha}{2u}\Big)^Ke^{-K/2}\cos2k_Fx
\end{equation}
which has the same phase as at $K=1$, Eq.~\eqref{eq:dnfree}.

\section{Non-Hermitian ionic $t$--$V$ chain}\label{sec:dmrg}

A lattice realization of Eq.~\eqref{eq:H} is the non-Hermitian ionic $t$--$V$ chain,
\begin{equation}
H_{\rm lat}=-t\sum_j\big(c_j^\dagger c_{j+1}+{\rm h.c.}\big)+i\gamma\sum_j(-1)^jn_j+V\sum_jn_jn_{j+1}
\label{ionictV}
\end{equation}
at half filling with $N$ sites, i.e. spinless fermions with nearest-neighbour hopping and interaction in a staggered imaginary potential (the
zero-dimerization limit of a non-Hermitian Rice–Mele model~\cite{ricemele}). Via a Jordan–Wigner transformation, it is
equivalent to an XXZ chain in a staggered imaginary magnetic field~\cite{giorgi}. 

Linearizing at $k_F=\pi/2$, 
$c_j\simeq e^{ik_Fj}R(j)+e^{-ik_Fj}L(j)$, the staggered potential becomes
$i\gamma(R^\dagger L+L^\dagger R)$, so the lattice model maps directly onto Eq.~\eqref{eq:H} with
$v=2t$, $g=\gamma$, $g_2=4V$ with $\gamma\ll t$.
For $\gamma\neq0$ the staggered potential explicitly breaks the sublattice symmetry, and umklapp favours the same CDW, though with a hermitian Mott gap.
Consequently, only the window $1/2<K<1$ is accessible, and beyond $V=2t$ umklapp takes over and the EP physics fades out.
The free point $V=0$ is singular: there the exceptional points lie on the real momentum axis and 
the right-state correlations decay algebraically. This is shown in Fig. \ref{fig:greenep} by putting Eq. \eqref{ionictV} on a ring for $V=0$ and
evaluating the single particle momentum eigenstates to build up the Green's function.
In the presence of finite $V$, we compute the right stationary state with matrix-product states 
(MPS)~\cite{fishman2022itensor,fishman2022codebase}: time evolution followed by non-Hermitian DMRG (End Matter)

\begin{figure}[t]
\centering
\includegraphics[width=0.48\textwidth]{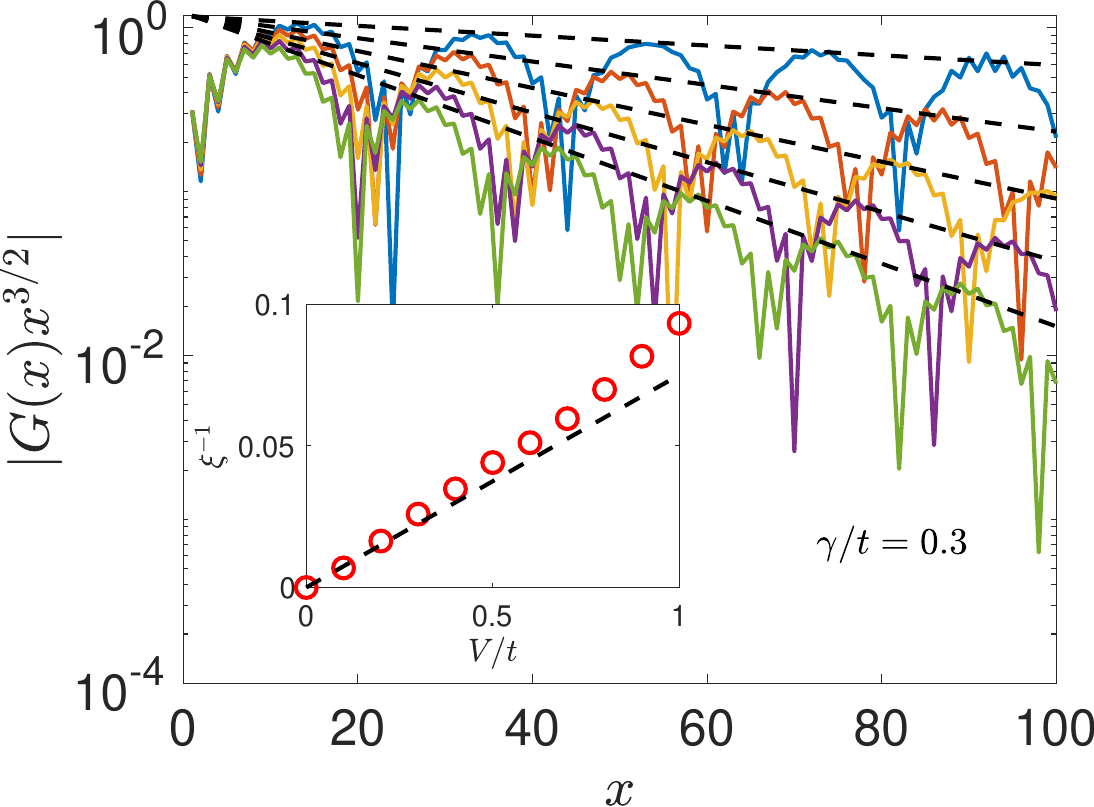}
\caption{Exponential decay of the interacting Green's function from MPS calculations with $N=200$ sites and open
boundary conditions, for $\gamma=0.3 t$ and $V/t=0.1,0.2,\dots,0.5$ (top to bottom). Correlations are measured in the middle of the chain between site 50 and $50+x$
as $G(x)=\langle c^\dagger_{50} c_{50+x}\rangle$. 
Black dashed lines: exponential fits of the envelope.
Inset: extracted inverse correlation length (symbols), compared with perturbation theory (dashed),
$\xi^{-1}\approx \gamma V/4t^2$.}
\label{fig:greendecayinteraction}
\end{figure}

The numerics confirm the analytical results. At $V=0$ we find the CDW $\langle n_j\rangle-\frac12=(-1)^j\gamma/8t$,
the lattice form of Eq.~\eqref{eq:dnfree}, and $|x|^{-3/2}$ tails in the Green's function (Fig.~\ref{fig:greenep}) from single particle exact diagonalization. For
small $V>0$ the correlations decay exponentially with $\xi^{-1}\simeq V\gamma/4t^2$ (Fig.~\ref{fig:greendecayinteraction}) from MPS calculations, 
predicted in the weak coupling limit
in Eq. \eqref{eq:xi}.
Results for $V<0$ follow exactly from those for $|V|$: combined with complex conjugation, the gauge transformation
$c_j\to(-1)^jc_j$ maps $H_{\rm lat}(-V)$ onto $-H_{\rm lat}(V)^*$, which preserves $\im E$ and flips $\re E$, so that
$\langle c_i^\dagger c_j\rangle_{-V}=(-1)^{i+j}\langle c_i^\dagger c_j\rangle_V^*$. For $V>0$ the stationary state also has
the lowest $\re E$ and connects to the XXZ ground state as $\gamma\to0$; for $V<0$ it has the \emph{largest} $\re E$ and
connects to the highest excited state instead, which is the ground state of $|V|$.



\section{Discussion}

In one dimension, interactions usually do not destroy criticality: they turn a Fermi gas into a Luttinger liquid
and merely renormalize its exponents. Non-Hermitian EPs reverse this logic. 
Free tachyons mimic a Luttinger liquid: the momentum distribution is continuous but non-analytic, and correlations decay as $|x|^{-3/2}$. 
Here, however, the exponent is fixed by the square-root branch point of the EP rather than by interactions, and the Fermi points are split into two EPs bounding a flat window. 
The difference becomes drastic once interactions are included: rather than renormalizing the exponent, they move the EPs off the real momentum axis and 
replace the power laws by exponential decay. 
This is driven
entirely by the $\mathcal{PT}$-broken modes. 
The same mechanism tames the tachyon: its imaginary mass becomes complex, and the superluminal group velocity,
divergent at the free EPs, is capped and finally removed at strong coupling.

Our results suggest that exceptional points in interacting many-body systems are not protected by
non-Hermiticity alone: unless a symmetry pins them to the real axis~\cite{schafer}, interactions move them into the
complex plane, and their algebraic fingerprints in correlation functions are lost. Ultracold atoms in optical lattices with 
engineered loss~\cite{li2019,takasu}, where a staggered loss pattern realizes the
imaginary potential or quantum computers\cite{zhang2025,shen2025} offer a natural platform to observe the crossover from power-law to
exponential correlations.

\begin{acknowledgments}
This work was supported by the National Research, Development and Innovation Office - NKFIH  Project No. K142179,
by a grant of the Ministry of Research, Innovation and 
 Digitization, CNCS/CCCDI-UEFISCDI, under projects number
PN-IV-P1-PCE-2023-0159 and PN-IV-P1-PCE-2023-0987.
This work was also supported by the HUN-REN Hungarian Research Network through the Supported Research Groups
Programme, HUN-REN-BME-BCE Quantum Technology Research Group (TKCS-2024/34).
We acknowledge the Digital Government Development and Project Management Ltd.~for 
awarding us access to the Komondor HPC facility based in Hungary, and the computing infrastructure of 
the University of Oradea and IOSIN-PACTES at the Institute of Space Science -- INFLPR Subsidiary, Bucharest-M\u{a}gurele, Romania.
\end{acknowledgments}

\paragraph{AI usage.}  Claude contributed to writing the paper 
and was used to run auxiliary numerical
calculations  and check derivations.
All results, their interpretation, and the final wording
have been verified by the authors, who take responsibility for them.

\bibliographystyle{apsrev}
\bibliography{wboson1}

\begin{thebibliography}{10}
\expandafter\ifx\csname bibnamefont\endcsname\relax
  \def\bibnamefont#1{#1}\fi
\expandafter\ifx\csname bibfnamefont\endcsname\relax
  \def\bibfnamefont#1{#1}\fi
\expandafter\ifx\csname url\endcsname\relax
  \def\url#1{\texttt{#1}}\fi
\expandafter\ifx\csname urlprefix\endcsname\relax\def\urlprefix{URL }\fi
\providecommand{\bibinfo}[2]{#2}
\providecommand{\eprint}[2][]{\url{#2}}

\bibitem{carmichael}
\bibinfo{author}{\bibfnamefont{H.}~\bibnamefont{Carmichael}},
  \emph{\bibinfo{title}{An Open Systems Approach to Quantum Optics}}
  (\bibinfo{publisher}{Springer-Verlag}, \bibinfo{address}{Berlin},
  \bibinfo{year}{1993}).

\bibitem{daley}
\bibinfo{author}{\bibfnamefont{A.~J.} \bibnamefont{Daley}},
  \emph{\bibinfo{title}{Quantum trajectories and open many-body quantum
  systems}}, \bibinfo{journal}{Advances in Physics}
  \textbf{\bibinfo{volume}{63}}, \bibinfo{pages}{77} (\bibinfo{year}{2014}).

\bibitem{ashidareview}
\bibinfo{author}{\bibfnamefont{Y.}~\bibnamefont{Ashida}},
  \bibinfo{author}{\bibfnamefont{Z.}~\bibnamefont{Gong}}, \bibnamefont{and}
  \bibinfo{author}{\bibfnamefont{M.}~\bibnamefont{Ueda}},
  \emph{\bibinfo{title}{Non-hermitian physics}}, \bibinfo{journal}{Advances in
  Physics} \textbf{\bibinfo{volume}{69}}, \bibinfo{pages}{3}
  (\bibinfo{year}{2020}).

\bibitem{Bender2007}
\bibinfo{author}{\bibfnamefont{C.~M.} \bibnamefont{Bender}},
  \emph{\bibinfo{title}{Making sense of non-hermitian hamiltonians}},
  \bibinfo{journal}{Reports on Progress in Physics}
  \textbf{\bibinfo{volume}{70}}(\bibinfo{number}{6}), \bibinfo{pages}{947}
  (\bibinfo{year}{2007}).

\bibitem{bender2006}
\bibinfo{author}{\bibfnamefont{C.~M.} \bibnamefont{Bender}},
  \bibinfo{author}{\bibfnamefont{J.-H.} \bibnamefont{Chen}}, \bibnamefont{and}
  \bibinfo{author}{\bibfnamefont{K.~A.} \bibnamefont{Milton}},
  \emph{\bibinfo{title}{Pt-symmetric versus hermitian formulations of quantum
  mechanics}}, \bibinfo{journal}{Journal of Physics A: Mathematical and
  General} \textbf{\bibinfo{volume}{39}}(\bibinfo{number}{7}),
  \bibinfo{pages}{1657} (\bibinfo{year}{2006}).

\bibitem{mostafazadeh2002}
\bibinfo{author}{\bibfnamefont{A.}~\bibnamefont{Mostafazadeh}},
  \emph{\bibinfo{title}{Pseudo-hermiticity versus pt symmetry: The necessary
  condition for the reality of the spectrum of a non-hermitian hamiltonian}},
  \bibinfo{journal}{Journal of Mathematical Physics}
  \textbf{\bibinfo{volume}{43}}(\bibinfo{number}{1}), \bibinfo{pages}{205}
  (\bibinfo{year}{2002}).

\bibitem{Feng2014}
\bibinfo{author}{\bibfnamefont{L.}~\bibnamefont{Feng}},
  \bibinfo{author}{\bibfnamefont{Z.~J.} \bibnamefont{Wong}},
  \bibinfo{author}{\bibfnamefont{R.-M.} \bibnamefont{Ma}},
  \bibinfo{author}{\bibfnamefont{Y.}~\bibnamefont{Wang}}, \bibnamefont{and}
  \bibinfo{author}{\bibfnamefont{X.}~\bibnamefont{Zhang}},
  \emph{\bibinfo{title}{Single-mode laser by parity-time symmetry breaking}},
  \bibinfo{journal}{Science}
  \textbf{\bibinfo{volume}{346}}(\bibinfo{number}{6212}), \bibinfo{pages}{972}
  (\bibinfo{year}{2014}).

\bibitem{hodaei}
\bibinfo{author}{\bibfnamefont{H.}~\bibnamefont{Hodaei}},
  \bibinfo{author}{\bibfnamefont{A.~U.} \bibnamefont{Hassan}},
  \bibinfo{author}{\bibfnamefont{S.}~\bibnamefont{Wittek}},
  \bibinfo{author}{\bibfnamefont{H.}~\bibnamefont{Garcia-Gracia}},
  \bibinfo{author}{\bibfnamefont{R.}~\bibnamefont{El-Ganainy}},
  \bibinfo{author}{\bibfnamefont{D.~N.} \bibnamefont{Christodoulides}},
  \bibnamefont{and}
  \bibinfo{author}{\bibfnamefont{M.}~\bibnamefont{Khajavikhan}},
  \emph{\bibinfo{title}{Enhanced sensitivity at higher-order exceptional
  points}}, \bibinfo{journal}{Nature} \textbf{\bibinfo{volume}{548}},
  \bibinfo{pages}{187} (\bibinfo{year}{2017}).

\bibitem{ElGanainy2018}
\bibinfo{author}{\bibfnamefont{R.}~\bibnamefont{El-Ganainy}},
  \bibinfo{author}{\bibfnamefont{K.~G.} \bibnamefont{Makris}},
  \bibinfo{author}{\bibfnamefont{M.}~\bibnamefont{Khajavikhan}},
  \bibinfo{author}{\bibfnamefont{Z.~H.} \bibnamefont{Musslimani}},
  \bibinfo{author}{\bibfnamefont{S.}~\bibnamefont{Rotter}}, \bibnamefont{and}
  \bibinfo{author}{\bibfnamefont{D.~N.} \bibnamefont{Christodoulides}},
  \emph{\bibinfo{title}{Non-hermitian physics and pt symmetry}},
  \bibinfo{journal}{Nat. Phys.}
  \textbf{\bibinfo{volume}{14}}(\bibinfo{number}{1}), \bibinfo{pages}{11}
  (\bibinfo{year}{2018}).

\bibitem{El-Ganainy2019}
\bibinfo{author}{\bibfnamefont{R.}~\bibnamefont{El-Ganainy}},
  \bibinfo{author}{\bibfnamefont{M.}~\bibnamefont{Khajavikhan}},
  \bibinfo{author}{\bibfnamefont{D.~N.} \bibnamefont{Christodoulides}},
  \bibnamefont{and} \bibinfo{author}{\bibfnamefont{S.~K.}
  \bibnamefont{Ozdemir}}, \emph{\bibinfo{title}{The dawn of non-hermitian
  optics}}, \bibinfo{journal}{Commun. Phys.}
  \textbf{\bibinfo{volume}{2}}(\bibinfo{number}{1}), \bibinfo{pages}{37}
  (\bibinfo{year}{2019}).

\bibitem{Lin2011}
\bibinfo{author}{\bibfnamefont{Z.}~\bibnamefont{Lin}},
  \bibinfo{author}{\bibfnamefont{H.}~\bibnamefont{Ramezani}},
  \bibinfo{author}{\bibfnamefont{T.}~\bibnamefont{Eichelkraut}},
  \bibinfo{author}{\bibfnamefont{T.}~\bibnamefont{Kottos}},
  \bibinfo{author}{\bibfnamefont{H.}~\bibnamefont{Cao}}, \bibnamefont{and}
  \bibinfo{author}{\bibfnamefont{D.~N.} \bibnamefont{Christodoulides}},
  \emph{\bibinfo{title}{Unidirectional invisibility induced by
  $\mathcal{P}\mathcal{T}$-symmetric periodic structures}},
  \bibinfo{journal}{Phys. Rev. Lett.} \textbf{\bibinfo{volume}{106}},
  \bibinfo{pages}{213901} (\bibinfo{year}{2011}).

\bibitem{zeuner}
\bibinfo{author}{\bibfnamefont{J.~M.} \bibnamefont{Zeuner}},
  \bibinfo{author}{\bibfnamefont{M.~C.} \bibnamefont{Rechtsman}},
  \bibinfo{author}{\bibfnamefont{Y.}~\bibnamefont{Plotnik}},
  \bibinfo{author}{\bibfnamefont{Y.}~\bibnamefont{Lumer}},
  \bibinfo{author}{\bibfnamefont{S.}~\bibnamefont{Nolte}},
  \bibinfo{author}{\bibfnamefont{M.~S.} \bibnamefont{Rudner}},
  \bibinfo{author}{\bibfnamefont{M.}~\bibnamefont{Segev}}, \bibnamefont{and}
  \bibinfo{author}{\bibfnamefont{A.}~\bibnamefont{Szameit}},
  \emph{\bibinfo{title}{Observation of a topological transition in the bulk of
  a non-hermitian system}}, \bibinfo{journal}{Phys. Rev. Lett.}
  \textbf{\bibinfo{volume}{115}}, \bibinfo{pages}{040402}
  (\bibinfo{year}{2015}).

\bibitem{gongprx}
\bibinfo{author}{\bibfnamefont{Z.}~\bibnamefont{Gong}},
  \bibinfo{author}{\bibfnamefont{Y.}~\bibnamefont{Ashida}},
  \bibinfo{author}{\bibfnamefont{K.}~\bibnamefont{Kawabata}},
  \bibinfo{author}{\bibfnamefont{K.}~\bibnamefont{Takasan}},
  \bibinfo{author}{\bibfnamefont{S.}~\bibnamefont{Higashikawa}},
  \bibnamefont{and} \bibinfo{author}{\bibfnamefont{M.}~\bibnamefont{Ueda}},
  \emph{\bibinfo{title}{Topological phases of non-hermitian systems}},
  \bibinfo{journal}{Phys. Rev. X} \textbf{\bibinfo{volume}{8}},
  \bibinfo{pages}{031079} (\bibinfo{year}{2018}).

\bibitem{Bergholtz2021}
\bibinfo{author}{\bibfnamefont{E.~J.} \bibnamefont{Bergholtz}},
  \bibinfo{author}{\bibfnamefont{J.~C.} \bibnamefont{Budich}},
  \bibnamefont{and} \bibinfo{author}{\bibfnamefont{F.~K.} \bibnamefont{Kunst}},
  \emph{\bibinfo{title}{Exceptional topology of non-hermitian systems}},
  \bibinfo{journal}{Rev. Mod. Phys.} \textbf{\bibinfo{volume}{93}},
  \bibinfo{pages}{015005} (\bibinfo{year}{2021}).

\bibitem{gao2015}
\bibinfo{author}{\bibfnamefont{T.}~\bibnamefont{Gao}},
  \bibinfo{author}{\bibfnamefont{E.}~\bibnamefont{Estrecho}},
  \bibinfo{author}{\bibfnamefont{K.~Y.} \bibnamefont{Bliokh}},
  \bibinfo{author}{\bibfnamefont{T.~C.~H.} \bibnamefont{Liew}},
  \bibinfo{author}{\bibfnamefont{M.~D.} \bibnamefont{Fraser}},
  \bibinfo{author}{\bibfnamefont{S.}~\bibnamefont{Brodbeck}},
  \bibinfo{author}{\bibfnamefont{M.}~\bibnamefont{Kamp}},
  \bibinfo{author}{\bibfnamefont{C.}~\bibnamefont{Schneider}},
  \bibinfo{author}{\bibfnamefont{S.}~\bibnamefont{H{\"o}fling}},
  \bibinfo{author}{\bibfnamefont{Y.}~\bibnamefont{Yamamoto}},
  \bibinfo{author}{\bibfnamefont{F.}~\bibnamefont{Nori}},
  \bibinfo{author}{\bibfnamefont{Y.~S.} \bibnamefont{Kivshar}}, \emph{et~al.},
  \emph{\bibinfo{title}{Observation of non-hermitian degeneracies in a chaotic
  exciton-polariton billiard}}, \bibinfo{journal}{Nature}
  \textbf{\bibinfo{volume}{526}}, \bibinfo{pages}{554} (\bibinfo{year}{2015}).

\bibitem{PRXQ}
\bibinfo{author}{\bibfnamefont{L.}~\bibnamefont{Xiao}},
  \bibinfo{author}{\bibfnamefont{D.}~\bibnamefont{Qu}},
  \bibinfo{author}{\bibfnamefont{K.}~\bibnamefont{Wang}},
  \bibinfo{author}{\bibfnamefont{H.-W.} \bibnamefont{Li}},
  \bibinfo{author}{\bibfnamefont{J.-Y.} \bibnamefont{Dai}},
  \bibinfo{author}{\bibfnamefont{B.}~\bibnamefont{D\'ora}},
  \bibinfo{author}{\bibfnamefont{M.}~\bibnamefont{Heyl}},
  \bibinfo{author}{\bibfnamefont{R.}~\bibnamefont{Moessner}},
  \bibinfo{author}{\bibfnamefont{W.}~\bibnamefont{Yi}}, \bibnamefont{and}
  \bibinfo{author}{\bibfnamefont{P.}~\bibnamefont{Xue}},
  \emph{\bibinfo{title}{Non-hermitian kibble-zurek mechanism with tunable
  complexity in single-photon interferometry}}, \bibinfo{journal}{PRX Quantum}
  \textbf{\bibinfo{volume}{2}}, \bibinfo{pages}{020313} (\bibinfo{year}{2021}).

\bibitem{Lee2015}
\bibinfo{author}{\bibfnamefont{T.~E.} \bibnamefont{Lee}},
  \bibinfo{author}{\bibfnamefont{U.}~\bibnamefont{Alvarez-Rodriguez}},
  \bibinfo{author}{\bibfnamefont{X.-H.} \bibnamefont{Cheng}},
  \bibinfo{author}{\bibfnamefont{L.}~\bibnamefont{Lamata}}, \bibnamefont{and}
  \bibinfo{author}{\bibfnamefont{E.}~\bibnamefont{Solano}},
  \emph{\bibinfo{title}{Tachyon physics with trapped ions}},
  \bibinfo{journal}{Phys. Rev. A} \textbf{\bibinfo{volume}{92}},
  \bibinfo{pages}{032129} (\bibinfo{year}{2015}).

\bibitem{barontini}
\bibinfo{author}{\bibfnamefont{G.}~\bibnamefont{Barontini}},
  \bibinfo{author}{\bibfnamefont{R.}~\bibnamefont{Labouvie}},
  \bibinfo{author}{\bibfnamefont{F.}~\bibnamefont{Stubenrauch}},
  \bibinfo{author}{\bibfnamefont{A.}~\bibnamefont{Vogler}},
  \bibinfo{author}{\bibfnamefont{V.}~\bibnamefont{Guarrera}}, \bibnamefont{and}
  \bibinfo{author}{\bibfnamefont{H.}~\bibnamefont{Ott}},
  \emph{\bibinfo{title}{Controlling the dynamics of an open many-body quantum
  system with localized dissipation}}, \bibinfo{journal}{Phys. Rev. Lett.}
  \textbf{\bibinfo{volume}{110}}, \bibinfo{pages}{035302}
  (\bibinfo{year}{2013}).

\bibitem{Syassen}
\bibinfo{author}{\bibfnamefont{N.}~\bibnamefont{Syassen}},
  \bibinfo{author}{\bibfnamefont{D.~M.} \bibnamefont{Bauer}},
  \bibinfo{author}{\bibfnamefont{M.}~\bibnamefont{Lettner}},
  \bibinfo{author}{\bibfnamefont{T.}~\bibnamefont{Volz}},
  \bibinfo{author}{\bibfnamefont{D.}~\bibnamefont{Dietze}},
  \bibinfo{author}{\bibfnamefont{J.~J.} \bibnamefont{Garc{\'\i}a-Ripoll}},
  \bibinfo{author}{\bibfnamefont{J.~I.} \bibnamefont{Cirac}},
  \bibinfo{author}{\bibfnamefont{G.}~\bibnamefont{Rempe}}, \bibnamefont{and}
  \bibinfo{author}{\bibfnamefont{S.}~\bibnamefont{D{\"u}rr}},
  \emph{\bibinfo{title}{Strong dissipation inhibits losses and induces
  correlations in cold molecular gases}}, \bibinfo{journal}{Science}
  \textbf{\bibinfo{volume}{320}}(\bibinfo{number}{5881}), \bibinfo{pages}{1329}
  (\bibinfo{year}{2008}).

\bibitem{Labouvie}
\bibinfo{author}{\bibfnamefont{R.}~\bibnamefont{Labouvie}},
  \bibinfo{author}{\bibfnamefont{B.}~\bibnamefont{Santra}},
  \bibinfo{author}{\bibfnamefont{S.}~\bibnamefont{Heun}}, \bibnamefont{and}
  \bibinfo{author}{\bibfnamefont{H.}~\bibnamefont{Ott}},
  \emph{\bibinfo{title}{Bistability in a driven-dissipative superfluid}},
  \bibinfo{journal}{Phys. Rev. Lett.} \textbf{\bibinfo{volume}{116}},
  \bibinfo{pages}{235302} (\bibinfo{year}{2016}).

\bibitem{li2019}
\bibinfo{author}{\bibfnamefont{J.}~\bibnamefont{Li}},
  \bibinfo{author}{\bibfnamefont{A.~K.} \bibnamefont{Harter}},
  \bibinfo{author}{\bibfnamefont{J.}~\bibnamefont{Liu}},
  \bibinfo{author}{\bibfnamefont{L.}~\bibnamefont{de~Melo}},
  \bibinfo{author}{\bibfnamefont{Y.~N.} \bibnamefont{Joglekar}},
  \bibnamefont{and} \bibinfo{author}{\bibfnamefont{L.}~\bibnamefont{Luo}},
  \emph{\bibinfo{title}{Observation of parity-time symmetry breaking
  transitions in a dissipative {F}loquet system of ultracold atoms}},
  \bibinfo{journal}{Nat. Commun.} \textbf{\bibinfo{volume}{10}},
  \bibinfo{pages}{855} (\bibinfo{year}{2019}).

\bibitem{takasu}
\bibinfo{author}{\bibfnamefont{Y.}~\bibnamefont{Takasu}},
  \bibinfo{author}{\bibfnamefont{T.}~\bibnamefont{Yagami}},
  \bibinfo{author}{\bibfnamefont{Y.}~\bibnamefont{Ashida}},
  \bibinfo{author}{\bibfnamefont{R.}~\bibnamefont{Hamazaki}},
  \bibinfo{author}{\bibfnamefont{Y.}~\bibnamefont{Kuno}}, \bibnamefont{and}
  \bibinfo{author}{\bibfnamefont{Y.}~\bibnamefont{Takahashi}},
  \emph{\bibinfo{title}{{PT-symmetric non-Hermitian quantum many-body system
  using ultracold atoms in an optical lattice with controlled dissipation}}},
  \bibinfo{journal}{Progress of Theoretical and Experimental Physics}
  \textbf{\bibinfo{volume}{2020}}(\bibinfo{number}{12}) (\bibinfo{year}{2020}),
  \bibinfo{note}{12A110}.

\bibitem{heiss}
\bibinfo{author}{\bibfnamefont{W.~D.} \bibnamefont{Heiss}},
  \emph{\bibinfo{title}{The physics of exceptional points}},
  \bibinfo{journal}{J. Phys. A: Math. Theor.}
  \textbf{\bibinfo{volume}{45}}(\bibinfo{number}{44}), \bibinfo{pages}{444016}
  (\bibinfo{year}{2012}).

\bibitem{dora2019kibble}
\bibinfo{author}{\bibfnamefont{B.}~\bibnamefont{D{\'o}ra}},
  \bibinfo{author}{\bibfnamefont{M.}~\bibnamefont{Heyl}}, \bibnamefont{and}
  \bibinfo{author}{\bibfnamefont{R.}~\bibnamefont{Moessner}},
  \emph{\bibinfo{title}{The {K}ibble-{Z}urek mechanism at exceptional points}},
  \bibinfo{journal}{Nat. Commun.} \textbf{\bibinfo{volume}{10}},
  \bibinfo{pages}{2254} (\bibinfo{year}{2019}).

\bibitem{shen2018}
\bibinfo{author}{\bibfnamefont{H.}~\bibnamefont{Shen}},
  \bibinfo{author}{\bibfnamefont{B.}~\bibnamefont{Zhen}}, \bibnamefont{and}
  \bibinfo{author}{\bibfnamefont{L.}~\bibnamefont{Fu}},
  \emph{\bibinfo{title}{Topological band theory for non-{H}ermitian
  {H}amiltonians}}, \bibinfo{journal}{Phys. Rev. Lett.}
  \textbf{\bibinfo{volume}{120}}, \bibinfo{pages}{146402}
  (\bibinfo{year}{2018}).

\bibitem{zhou2018}
\bibinfo{author}{\bibfnamefont{H.}~\bibnamefont{Zhou}},
  \bibinfo{author}{\bibfnamefont{C.}~\bibnamefont{Peng}},
  \bibinfo{author}{\bibfnamefont{Y.}~\bibnamefont{Yoon}},
  \bibinfo{author}{\bibfnamefont{C.~W.} \bibnamefont{Hsu}},
  \bibinfo{author}{\bibfnamefont{K.~A.} \bibnamefont{Nelson}},
  \bibinfo{author}{\bibfnamefont{L.}~\bibnamefont{Fu}},
  \bibinfo{author}{\bibfnamefont{J.~D.} \bibnamefont{Joannopoulos}},
  \bibinfo{author}{\bibfnamefont{M.}~\bibnamefont{Solja{\v{c}}i{\'c}}},
  \bibnamefont{and} \bibinfo{author}{\bibfnamefont{B.}~\bibnamefont{Zhen}},
  \emph{\bibinfo{title}{Observation of bulk {F}ermi arc and polarization half
  charge from paired exceptional points}}, \bibinfo{journal}{Science}
  \textbf{\bibinfo{volume}{359}}, \bibinfo{pages}{1009} (\bibinfo{year}{2018}).

\bibitem{feinberg}
\bibinfo{author}{\bibfnamefont{G.}~\bibnamefont{Feinberg}},
  \emph{\bibinfo{title}{Possibility of faster-than-light particles}},
  \bibinfo{journal}{Phys. Rev.} \textbf{\bibinfo{volume}{159}},
  \bibinfo{pages}{1089} (\bibinfo{year}{1967}).

\bibitem{Song2020}
\bibinfo{author}{\bibfnamefont{W.}~\bibnamefont{Song}},
  \bibinfo{author}{\bibfnamefont{S.}~\bibnamefont{Gao}},
  \bibinfo{author}{\bibfnamefont{H.}~\bibnamefont{Li}},
  \bibinfo{author}{\bibfnamefont{C.}~\bibnamefont{Chen}},
  \bibinfo{author}{\bibfnamefont{S.}~\bibnamefont{Wu}},
  \bibinfo{author}{\bibfnamefont{S.}~\bibnamefont{Zhu}}, \bibnamefont{and}
  \bibinfo{author}{\bibfnamefont{T.}~\bibnamefont{Li}},
  \emph{\bibinfo{title}{Demonstration of imaginary-mass particles by optical
  simulation in non-hermitian systems}} \bibinfo{note}{{a}rXiv:2011.08496}.

\bibitem{linresp2}
\bibinfo{author}{\bibfnamefont{D.}~\bibnamefont{Sticlet}},
  \bibinfo{author}{\bibfnamefont{B.}~\bibnamefont{D{\'o}ra}}, \bibnamefont{and}
  \bibinfo{author}{\bibfnamefont{C.~P.} \bibnamefont{Moca}},
  \emph{\bibinfo{title}{Kubo formula for non-hermitian systems and tachyon
  optical conductivity}}, \bibinfo{journal}{Phys. Rev. Lett.}
  \textbf{\bibinfo{volume}{128}}, \bibinfo{pages}{016802}
  (\bibinfo{year}{2022}).

\bibitem{yu2024nonhermitian}
\bibinfo{author}{\bibfnamefont{X.-J.} \bibnamefont{Yu}},
  \bibinfo{author}{\bibfnamefont{Z.}~\bibnamefont{Pan}},
  \bibinfo{author}{\bibfnamefont{L.}~\bibnamefont{Xu}}, \bibnamefont{and}
  \bibinfo{author}{\bibfnamefont{Z.-X.} \bibnamefont{Li}},
  \emph{\bibinfo{title}{Non-{H}ermitian strongly interacting {D}irac
  fermions}}, \bibinfo{journal}{Phys. Rev. Lett.}
  \textbf{\bibinfo{volume}{132}}, \bibinfo{pages}{116503}
  (\bibinfo{year}{2024}).

\bibitem{zhong2025density}
\bibinfo{author}{\bibfnamefont{P.}~\bibnamefont{Zhong}},
  \bibinfo{author}{\bibfnamefont{W.}~\bibnamefont{Pan}},
  \bibinfo{author}{\bibfnamefont{H.}~\bibnamefont{Lin}},
  \bibinfo{author}{\bibfnamefont{X.}~\bibnamefont{Wang}}, \bibnamefont{and}
  \bibinfo{author}{\bibfnamefont{S.}~\bibnamefont{Hu}},
  \emph{\bibinfo{title}{Density matrix renormalization group algorithm for
  non-{H}ermitian systems}}, \bibinfo{journal}{Phys. Rev. Lett.}
  \textbf{\bibinfo{volume}{135}}, \bibinfo{pages}{106502}
  (\bibinfo{year}{2025}).

\bibitem{kozii}
\bibinfo{author}{\bibfnamefont{V.}~\bibnamefont{Kozii}} \bibnamefont{and}
  \bibinfo{author}{\bibfnamefont{L.}~\bibnamefont{Fu}},
  \emph{\bibinfo{title}{Non-{H}ermitian topological theory of finite-lifetime
  quasiparticles: prediction of bulk {F}ermi arc due to exceptional point}},
  \bibinfo{journal}{arXiv:1708.05841}  (\bibinfo{year}{2017}).

\bibitem{rausch2021}
\bibinfo{author}{\bibfnamefont{R.}~\bibnamefont{Rausch}},
  \bibinfo{author}{\bibfnamefont{R.}~\bibnamefont{Peters}}, \bibnamefont{and}
  \bibinfo{author}{\bibfnamefont{T.}~\bibnamefont{Yoshida}},
  \emph{\bibinfo{title}{Exceptional points in the one-dimensional {H}ubbard
  model}}, \bibinfo{journal}{New J. Phys.} \textbf{\bibinfo{volume}{23}},
  \bibinfo{pages}{013011} (\bibinfo{year}{2021}).

\bibitem{schafer}
\bibinfo{author}{\bibfnamefont{R.}~\bibnamefont{Sch{\"a}fer}},
  \bibinfo{author}{\bibfnamefont{J.~C.} \bibnamefont{Budich}},
  \bibnamefont{and} \bibinfo{author}{\bibfnamefont{D.~J.} \bibnamefont{Luitz}},
  \emph{\bibinfo{title}{Symmetry protected exceptional points of interacting
  fermions}}, \bibinfo{journal}{Phys. Rev. Res.} \textbf{\bibinfo{volume}{4}},
  \bibinfo{pages}{033181} (\bibinfo{year}{2022}).

\bibitem{ashidasinegordon}
\bibinfo{author}{\bibfnamefont{Y.}~\bibnamefont{Ashida}},
  \bibinfo{author}{\bibfnamefont{S.}~\bibnamefont{Furukawa}}, \bibnamefont{and}
  \bibinfo{author}{\bibfnamefont{M.}~\bibnamefont{Ueda}},
  \emph{\bibinfo{title}{Parity-time-symmetric quantum critical phenomena}},
  \bibinfo{journal}{Nat. Commun.} \textbf{\bibinfo{volume}{8}},
  \bibinfo{pages}{15791} (\bibinfo{year}{2017}).

\bibitem{dora2022}
\bibinfo{author}{\bibfnamefont{B.}~\bibnamefont{D{\'o}ra}},
  \bibinfo{author}{\bibfnamefont{D.}~\bibnamefont{Sticlet}}, \bibnamefont{and}
  \bibinfo{author}{\bibfnamefont{C.~P.} \bibnamefont{Moca}},
  \emph{\bibinfo{title}{Correlations at pt-symmetric quantum critical point}},
  \bibinfo{journal}{Phys. Rev. Lett.} \textbf{\bibinfo{volume}{128}},
  \bibinfo{pages}{146804} (\bibinfo{year}{2022}).

\bibitem{yamamoto}
\bibinfo{author}{\bibfnamefont{K.}~\bibnamefont{Yamamoto}},
  \bibinfo{author}{\bibfnamefont{M.}~\bibnamefont{Nakagawa}},
  \bibinfo{author}{\bibfnamefont{M.}~\bibnamefont{Tezuka}},
  \bibinfo{author}{\bibfnamefont{M.}~\bibnamefont{Ueda}}, \bibnamefont{and}
  \bibinfo{author}{\bibfnamefont{N.}~\bibnamefont{Kawakami}},
  \emph{\bibinfo{title}{Universal properties of dissipative tomonaga-luttinger
  liquids: Case study of a non-hermitian xxz spin chain}},
  \bibinfo{journal}{Phys. Rev. B} \textbf{\bibinfo{volume}{105}},
  \bibinfo{pages}{205125} (\bibinfo{year}{2022}).

\bibitem{schwardt}
\bibinfo{author}{\bibfnamefont{J.}~\bibnamefont{Schwardt}},
  \bibinfo{author}{\bibfnamefont{B.}~\bibnamefont{Michen}},
  \bibinfo{author}{\bibfnamefont{C.}~\bibnamefont{Lehmann}}, \bibnamefont{and}
  \bibinfo{author}{\bibfnamefont{J.~C.} \bibnamefont{Budich}},
  \emph{\bibinfo{title}{Exceptional luttinger liquids from sublattice-dependent
  interaction}}, \bibinfo{journal}{Phys. Rev. B}
  \textbf{\bibinfo{volume}{110}}, \bibinfo{pages}{245146}
  (\bibinfo{year}{2024}).

\bibitem{giamarchi}
\bibinfo{author}{\bibfnamefont{T.}~\bibnamefont{Giamarchi}},
  \emph{\bibinfo{title}{Quantum Physics in One Dimension}}
  (\bibinfo{publisher}{Oxford University Press}, \bibinfo{address}{Oxford},
  \bibinfo{year}{2004}).

\bibitem{delft}
\bibinfo{author}{\bibfnamefont{J.}~\bibnamefont{von Delft}} \bibnamefont{and}
  \bibinfo{author}{\bibfnamefont{H.}~\bibnamefont{Schoeller}},
  \emph{\bibinfo{title}{Bosonization for beginners -- refermionization for
  experts}}, \bibinfo{journal}{Ann. Phys. (Leipzig)}
  \textbf{\bibinfo{volume}{7}}, \bibinfo{pages}{225} (\bibinfo{year}{1998}).

\bibitem{nersesyan}
\bibinfo{author}{\bibfnamefont{A.~O.} \bibnamefont{Gogolin}},
  \bibinfo{author}{\bibfnamefont{A.~A.} \bibnamefont{Nersesyan}},
  \bibnamefont{and} \bibinfo{author}{\bibfnamefont{A.~M.}
  \bibnamefont{Tsvelik}}, \emph{\bibinfo{title}{Bosonization and Strongly
  Correlated Systems}} (\bibinfo{publisher}{Cambridge University Press},
  \bibinfo{address}{Cambridge}, \bibinfo{year}{1998}).

\bibitem{lutheremery}
\bibinfo{author}{\bibfnamefont{A.}~\bibnamefont{Luther}} \bibnamefont{and}
  \bibinfo{author}{\bibfnamefont{V.~J.} \bibnamefont{Emery}},
  \emph{\bibinfo{title}{Backward scattering in the one-dimensional electron
  gas}}, \bibinfo{journal}{Phys. Rev. Lett.} \textbf{\bibinfo{volume}{33}},
  \bibinfo{pages}{589} (\bibinfo{year}{1974}).

\bibitem{gruner}
\bibinfo{author}{\bibfnamefont{G.}~\bibnamefont{Gr\"uner}},
  \emph{\bibinfo{title}{Density waves in solids}}
  (\bibinfo{publisher}{Addison-Wesley}, \bibinfo{address}{Reading},
  \bibinfo{year}{1994}).

\bibitem{gradstein}
\bibinfo{author}{\bibfnamefont{I.}~\bibnamefont{Gradshteyn}} \bibnamefont{and}
  \bibinfo{author}{\bibfnamefont{I.}~\bibnamefont{Ryzhik}},
  \emph{\bibinfo{title}{Table of Integrals, Series, and Products}}
  (\bibinfo{publisher}{Academic Press}, \bibinfo{address}{New York},
  \bibinfo{year}{2007}).

\bibitem{Note1}
\bibinfo{note}{The LL parameter in the weak coupling limit of Eq. \protect
  \eqref {eq:H} is $K=\protect \sqrt {(2\pi v+g_4-g_2)/(2\pi v+g_4+g_2)}$}.

\bibitem{naon2023path}
\bibinfo{author}{\bibfnamefont{C.~M.} \bibnamefont{Na{\'o}n}} \bibnamefont{and}
  \bibinfo{author}{\bibfnamefont{F.~A.} \bibnamefont{Schaposnik}},
  \emph{\bibinfo{title}{Path-integral bosonization of $d=2$ $\mathcal{PT}$
  symmetric models}}, \bibinfo{journal}{Mod. Phys. Lett. A}
  \textbf{\bibinfo{volume}{38}}, \bibinfo{pages}{2350015}
  (\bibinfo{year}{2023}).

\bibitem{kulkarni2022derivation}
\bibinfo{author}{\bibfnamefont{V.~M.} \bibnamefont{Kulkarni}},
  \emph{\bibinfo{title}{Derivation of a $\mathcal{PT}$-symmetric sine-{G}ordon
  model from a nonequilibrium {spin-boson} system via {K}eldysh functional
  integrals}} (\bibinfo{year}{2022}), \eprint{2211.00333}.

\bibitem{iuccisinegordon}
\bibinfo{author}{\bibfnamefont{A.}~\bibnamefont{Iucci}} \bibnamefont{and}
  \bibinfo{author}{\bibfnamefont{M.~A.} \bibnamefont{Cazalilla}},
  \emph{\bibinfo{title}{Quantum quench dynamics of the sine-gordon model in
  some solvable limits}}, \bibinfo{journal}{New J. Phys.}
  \textbf{\bibinfo{volume}{12}}, \bibinfo{pages}{055019}
  (\bibinfo{year}{2010}).

\bibitem{ricemele}
\bibinfo{author}{\bibfnamefont{M.~J.} \bibnamefont{Rice}} \bibnamefont{and}
  \bibinfo{author}{\bibfnamefont{E.~J.} \bibnamefont{Mele}},
  \emph{\bibinfo{title}{Elementary excitations of a linearly conjugated
  diatomic polymer}}, \bibinfo{journal}{Phys. Rev. Lett.}
  \textbf{\bibinfo{volume}{49}}, \bibinfo{pages}{1455} (\bibinfo{year}{1982}).

\bibitem{giorgi}
\bibinfo{author}{\bibfnamefont{G.~L.} \bibnamefont{Giorgi}},
  \emph{\bibinfo{title}{Spontaneous $\mathcal{P}\mathcal{T}$ symmetry breaking
  and quantum phase transitions in dimerized spin chains}},
  \bibinfo{journal}{Phys. Rev. B} \textbf{\bibinfo{volume}{82}},
  \bibinfo{pages}{052404} (\bibinfo{year}{2010}).

\bibitem{fishman2022itensor}
\bibinfo{author}{\bibfnamefont{M.}~\bibnamefont{Fishman}},
  \bibinfo{author}{\bibfnamefont{S.~R.} \bibnamefont{White}}, \bibnamefont{and}
  \bibinfo{author}{\bibfnamefont{E.~M.} \bibnamefont{Stoudenmire}},
  \emph{\bibinfo{title}{The {ITensor} software library for tensor network
  calculations}}, \bibinfo{journal}{SciPost Phys. Codebases}
  \textbf{\bibinfo{volume}{4}} (\bibinfo{year}{2022}).

\bibitem{fishman2022codebase}
\bibinfo{author}{\bibfnamefont{M.}~\bibnamefont{Fishman}},
  \bibinfo{author}{\bibfnamefont{S.~R.} \bibnamefont{White}}, \bibnamefont{and}
  \bibinfo{author}{\bibfnamefont{E.~M.} \bibnamefont{Stoudenmire}},
  \emph{\bibinfo{title}{Codebase release 0.3 for {ITensor}}},
  \bibinfo{journal}{SciPost Phys. Codebases}
  \textbf{\bibinfo{volume}{{4-r0.3}}} (\bibinfo{year}{2022}).

\bibitem{zhang2025}
\bibinfo{author}{\bibfnamefont{Y.}~\bibnamefont{Zhang}},
  \bibinfo{author}{\bibfnamefont{J.}~\bibnamefont{Carrasquilla}},
  \bibnamefont{and} \bibinfo{author}{\bibfnamefont{Y.~B.} \bibnamefont{Kim}},
  \emph{\bibinfo{title}{Observation of a non-hermitian supersonic mode on a
  trapped-ion quantum computer}}, \bibinfo{journal}{Nat. Commun.}
  \textbf{\bibinfo{volume}{16}}, \bibinfo{pages}{286} (\bibinfo{year}{2025}).

\bibitem{shen2025}
\bibinfo{author}{\bibfnamefont{R.}~\bibnamefont{Shen}},
  \bibinfo{author}{\bibfnamefont{T.}~\bibnamefont{Chen}},
  \bibinfo{author}{\bibfnamefont{B.}~\bibnamefont{Yang}}, \bibnamefont{and}
  \bibinfo{author}{\bibfnamefont{C.~H.} \bibnamefont{Lee}},
  \emph{\bibinfo{title}{Observation of the non-hermitian skin effect and fermi
  skin on a digital quantum computer}}, \bibinfo{journal}{Nat. Commun.}
  \textbf{\bibinfo{volume}{16}}, \bibinfo{pages}{1340} (\bibinfo{year}{2025}).

\bibitem{dmrgmps}
\bibinfo{author}{\bibfnamefont{U.}~\bibnamefont{Schollw{\"o}ck}},
  \emph{\bibinfo{title}{The density-matrix renormalization group in the age of
  matrix product states}}, \bibinfo{journal}{Annals of Physics}
  \textbf{\bibinfo{volume}{326}}, \bibinfo{pages}{96} (\bibinfo{year}{2011}).

\end{thebibliography}

\appendix

\section{Free fermions}\label{app:free}

\paragraph{Stationary state.}
The right eigenvector of $\mathcal H(p)$ with eigenvalue $E$ is $(u_p,w_p)\propto(vp+E,\,ig)$. The selected state
uses $E=+i\varepsilon_p$ for $|vp|<g$ and $E=-\varepsilon_p$ for $|vp|>g$, and contains one fermion per momentum. Orbitals
at different momenta are orthogonal, so the right-right one-body density matrix is diagonal in $p$, with
$n_R(p)=|u_p|^2$, $n_L(p)=1-n_R(p)$, and anomalous amplitude
\begin{equation}
m(p)=\langle L_p^\dagger R_p\rangle=w_{p_{EP}}u_p=\begin{cases}\dfrac{\varepsilon_p-ivp}{2g}, & |vp|<g,\\[2mm]
-\dfrac{ig}{2vp}, & |vp|>g.\end{cases}
\label{eq:mp}
\end{equation}
Inside the window $|vp+i\varepsilon_p|=g$, so every mode is an equal-weight superposition of right and left movers.
The odd part of $m(p)$ cancels in $F(0)=\int\frac{\dd p}{2\pi}m(p)$, leaving
$F(0)=\frac{1}{2\pi v}\int_{-g}^{g}\dd E\,\frac{\sqrt{g^2-E^2}}{2g}=\frac{g}{8v}$, independent of the cutoff. With
$\psi(x)=e^{ik_Fx}R+e^{-ik_Fx}L$, $\delta n(x)=2\re[e^{2ik_Fx}F(0)]$ gives Eq.~\eqref{eq:dnfree}.

\section{First-order perturbation theory}\label{app:pert}

\paragraph{Right eigenvector.}
For $H=H_0+H_{\rm int}$, the first-order correction to the right eigenvector is
$\delta|R\rangle=\sum_{n\ne0}|R_n\rangle\langle L_n|H_{\rm int}|R_0\rangle/(E_0-E_n)$, with biorthonormal
$\langle L_n|R_m\rangle=\delta_{nm}$. The left eigenvectors cannot be avoided: they are the dual basis needed to expand
$H_{\rm int}|R_0\rangle$ in the non-orthogonal right eigenbasis, and the solvability condition of
$(H_0-E_0)\delta|R\rangle=-(H_{\rm int}-E_1)|R_0\rangle$ fixes $E_1=\langle L_0|H_{\rm int}|R_0\rangle$. For a Slater
determinant $|R_0\rangle$, two-particle--two-hole admixtures do not change the one-body density matrix at this order,
and Wick's theorem applied to the one-particle--one-hole matrix elements produces a one-body potential built from
biorthogonal contractions $\langle c^\dagger c\rangle_b=\langle L_0|c^\dagger c|R_0\rangle$. Hence the right-right
one-body density matrix to first order is that of the right orbitals of $h_{\rm eff}=h_0+\Sigma$.

\paragraph{Self-energy.}
For couplings $aR^\dagger L+bL^\dagger R$ the free spectrum is $E^2=v^2p^2+ab$, and the Hellmann--Feynman theorem,
$\partial E/\partial\lambda=\langle L|\partial_\lambda H|R\rangle$, gives
$\langle L^\dagger R\rangle_b=a\Lambda$ and $\langle R^\dagger L\rangle_b=b\Lambda$, with $\Lambda=\int\frac{\dd p}{2\pi}e^{-\alpha|p|}/2E(p)$.
For $a=b=ig$ both equal $ig\Lambda$. The Hartree term involves
$\langle R^\dagger R-L^\dagger L\rangle_b=\int\frac{\dd p}{2\pi}\,vp/E(p)=0$ (odd integrand), and $g_4$ only renormalizes $v$.
The Fock term $-g_2(\langle L^\dagger R\rangle_bR^\dagger L+\langle R^\dagger L\rangle_bL^\dagger R)$ therefore gives
$ig\to ig\,\zeta$ with $\zeta=1-g_2\Lambda$. In $\Lambda$, the window contributes
$\frac{1}{2\pi v}\int_{-g}^{g}\frac{\dd E}{2i\sqrt{g^2-E^2}}=-\frac{i}{4v}$, and the lower band outside it
$-\frac{1}{2\pi v}K_0(\alpha g/v)\simeq-\frac{1}{2\pi v}[\ln\frac{2v}{\alpha g}-\gamma_E]$, which gives
Eq.~\eqref{eq:Lambda}.

\section{Semiclassical limit}\label{app:gauss}

\paragraph{Gaussian right state.}
With $\phi(x)=L^{-1/2}\sum_ke^{ikx}\phi_k$, $\Pi(x)=\partial_x\theta/\pi=L^{-1/2}\sum_ke^{ikx}\Pi_k$ and
$[\phi_k,\Pi_{k'}]=i\delta_{k+k',0}$, Eq.~\eqref{eq:Hsc} decouples into modes,
\begin{equation}
H\simeq E_{\rm cl}+\sum_k\Big[\frac{\pi uK}{2}\Pi_k\Pi_{-k}+\frac{\omega_k^2}{2\pi uK}\phi_k\phi_{-k}\Big],
\end{equation}
with $\omega_k$ from Eq.~\eqref{eq:omegak}. The selected stationary point $\phi=0$ has classical energy $E_{\rm cl}=+iLg/\pi\alpha$,
the other one ($\phi=\pi/2$) has $-iLg/\pi\alpha$. The right ground state is the Gaussian wave functional
\begin{equation}
\Psi[\phi]\propto\exp\Big(-\sum_k\frac{\omega_k}{2\pi uK}\,\phi_k\phi_{-k}\Big),
\end{equation}
normalizable because $\re\omega_k>0$. Since $|\Psi|^2$ is a real Gaussian with width set by $\re\omega_k$, while
$\Pi_k=-i\partial/\partial\phi_{-k}$ acts on the complex exponent, the right-right moments are
\begin{gather}
\langle\phi_k\phi_{-k}\rangle=\frac{\pi uK}{2\re\omega_k},\qquad
\langle\theta_k\theta_{-k}\rangle=\frac{\pi|\omega_k|^2}{2uK\,k^2\re\omega_k},\nonumber\\
\tfrac12\langle\{\phi_k,\theta_{-k}\}\rangle=-\frac{i\pi}{2k}\,\frac{\im\omega_k}{\re\omega_k},
\end{gather}
using $\theta_k=\pi\Pi_k/ik$. For a real frequency these reduce to the Hermitian values, and the $\phi$--$\theta$
correlation vanishes. In real space, with $w_\phi=u/\re\omega_k$,
$w_\theta=|\omega_k|^2/(uk^2\re\omega_k)$ and $s=\im\omega_k/\re\omega_k$,
\begin{gather}
\langle\phi(x)\phi(0)\rangle=\frac K2\int_0^\infty\!\dd k\,e^{-\alpha k}\cos(kx)\,w_\phi,\nonumber\\
\langle[\theta(x)-\theta(0)]^2\rangle=\frac1K\int_0^\infty\!\dd k\,e^{-\alpha k}(1-\cos kx)\,w_\theta,\nonumber\\
C_{\phi\theta}(x)\equiv\tfrac12\langle\{\phi(x),\theta(0)\}\rangle=\frac12\int_0^\infty\!\dd k\,\frac{\sin kx}{k}\,s .
\end{gather}
The weights are linear in $\omega_k$ and $\omega_k^*$,
\begin{gather}
w_\phi=-\frac{2u\im\omega_k}{\Delta^2},\qquad w_\theta=\frac{2\re\omega_k}{uk^2}+\frac{2u\im\omega_k}{\Delta^2},\nonumber\\
s=-\frac{\sqrt{(uk)^4+\Delta^4}-(uk)^2}{\Delta^2},
\end{gather}
which makes the Fourier integrals elementary Bessel transforms.

\paragraph{Correlators.}
With $R,L\propto e^{-i(\phi\mp\theta)}$, 
Gaussian averaging gives
\begin{align}
G(x)&=G^{\rm LL}(x)\exp\Big\{-\frac12\Big[Kf_\phi(x)+\frac1Kf_\theta(x)\Big]\Big\},\\
F(x)&=F(0)\Big(1+\frac{x^2}{\alpha^2}\Big)^{\frac{K-K^{-1}}{4}}\nonumber\\
&\quad\times\exp\Big\{\frac12\Big[Kf_\phi(x)-\frac1Kf_\theta(x)\Big]+2C_{\phi\theta}(x)\Big\},
\end{align}
where $G^{\rm LL}=\frac{i}{2\pi(x+i\alpha)}(\frac{\alpha^2}{x^2+\alpha^2})^{(K+K^{-1}-2)/4}$, the functions $f_{\phi,\theta}$ are
defined by $\langle[\phi(x)-\phi(0)]^2\rangle=K[\frac12\ln(1+x^2/\alpha^2)+f_\phi]$ and
$\langle[\theta(x)-\theta(0)]^2\rangle=K^{-1}[\frac12\ln(1+x^2/\alpha^2)+f_\theta]$, and
$F(0)=\frac{1}{2\pi\alpha}\langle e^{-2i\phi}\rangle=\frac{1}{2\pi\alpha}e^{-2\langle\phi^2\rangle}$ with
$\langle\phi^2\rangle=\frac K2[\ln\frac{2u}{\Delta\alpha}-\gamma_E+\frac12]$. The odd correlation $C_{\phi\theta}$ cancels in
$G$, which involves $\phi-\theta$ at both points, but not in $F$; the $\sgn(x)$-dependent commutators
$[\phi(x),\theta(0)]$ and $[\phi(0),\theta(x)]$ cancel in $F$, and $F$ is real, as required by parity.

\paragraph{Closed forms.}
With $z=e^{-i\pi/4}\Delta|x|/u$ (so $|z|=\Delta|x|/u$) and up to $O(\Delta\alpha/u)$,
\begin{align}
f_\phi&=\ln\frac{2}{|z|}+\frac12-\gamma_E-\frac{2}{|z|^2}\im\big[zK_1(z)\big],\\
f_\theta&=2\ln\frac{2}{|z|}-2\gamma_E-f_\phi\nonumber\\
&\quad+2\re\Big[-K_0(z)+z^2\!\int_0^1\!\dd y\,K_0(zy)+zK_1(z)-1\Big],
\end{align}
with $\int_0^1K_0(zy)\dd y=\frac\pi2[K_0\mathbf L_{-1}+K_1\mathbf L_0](z)$ and $\mathbf L_\nu$ modified Struve functions.

\paragraph{Validity.}
The Gaussian treatment requires $K\ll1$, $\Delta\alpha\ll u$ and $K\ln(u/\Delta\alpha)\ll1$; the last condition also ensures
that the classical energy $E_{\rm cl}$ dominates the zero-point correction, so that the selection rule picks $\phi=0$.

\section{\texorpdfstring{Numerical method}{Numerical method}}
The right stationary state is computed with an MPS code written for this work in Julia with the ITensor library~\cite{fishman2022itensor,fishman2022codebase},
with open boundary conditions. The Hamiltonian is a matrix-product operator of bond dimension 6 after a Jordan--Wigner transformation.
Because the local projected eigenproblem of a non-Hermitian Hamiltonian has spurious eigenvalues, a direct generalization of
ground-state DMRG does not target the state reliably (biorthonormal DMRG variants exist~\cite{zhong2025density}). We therefore proceed in two steps.
First, a N\'eel product state is evolved with second-order Trotter gates $\exp[-i(1-i\lambda)h_{j,j+1}\,dt]$ (TEBD~\cite{dmrgmps}) with $dt=0.1$
and $\lambda=0.3$. The rotation $\lambda>0$ orders the eigenstates by $\im E-\lambda\re E$ without changing the eigenvectors, and the Trotter
error is $O(dt^2)$. Second, the TEBD state is refined by non-Hermitian DMRG sweeps (\texttt{dmrg} of ITensorMPS with the same ordering of the local eigenvalues,
truncation cutoff $10^{-12}$, bond dimension $\chi\le300$), which lower the residual $\|(H-E)\psi\|/\|\psi\|$  to
$10^{-5}$ at $N=200$, a value set by the cutoff. Right-right equal-time correlators $\langle c_i^\dagger c_j\rangle$ are evaluated from the MPS.
The refined state is the same for $\lambda=0.1$, $0.3$, $1$; 
the identification of the target state at $N=200$ rests on this independence
and not on a measured gap in $\im E$ to the first excited state.
We also validated the code against exact diagonalization ($N=14$, $V=0.3t$ and against the exact
free-fermion state ($N=40$).

\end{document}